\documentclass[10pt,conference]{IEEEtran}

\usepackage{cite}

\ifCLASSINFOpdf
   \usepackage[pdftex]{graphicx}
   \graphicspath{{figs/}}
   \DeclareGraphicsExtensions{.pdf,.jpeg,.png}
\else
   \usepackage[dvips]{graphicx}
   \graphicspath{{../figs/}}
   \DeclareGraphicsExtensions{.eps}
\fi
\usepackage[cmex10]{amsmath}
\usepackage{amsthm}

\usepackage{booktabs}

\usepackage{algorithmic}
\usepackage{comment}

\usepackage{array}

\ifCLASSOPTIONcompsoc
  \usepackage[caption=false,font=normalsize,labelfont=sf,textfont=sf]{subfig}
\else
  \usepackage[caption=false,font=footnotesize]{subfig}
\fi
\usepackage{url}

\newif\iffinal
\finaltrue
\newcommand{\cmtid}{99999}

\iffinal
\else
\usepackage[switch]{lineno}
\fi

\begin{document}
%
\title{How Do We Know It Is Better?
Truth, Validity, and Evaluation in Behavioral Simulation of Virtual Humans}


\iffinal

\author{\IEEEauthorblockN{Soraia Raupp Musse}
\IEEEauthorblockA{VHLab, School of Technology and School of Humanities, PUCRS\\
Porto Alegre, Brazil\\
Email: soraia.musse@pucrs.br}}


%

\else
  \author{SIBGRAPI Paper ID: \cmtid \\ }
  \linenumbers
\fi

\maketitle

\begin{abstract}
Claims of improvement in computer vision and machine learning are commonly supported by comparisons against reference annotations or ground truth. Behavioral simulation poses a different epistemic problem. Crowd behavior, virtual human motion, navigation, gaze, social interaction, and decision-making are intrinsically variable: under apparently equivalent conditions, several outcomes may be behaviorally plausible. A real-world observation therefore establishes what happened, but not necessarily everything that could have happened. Indeed, even the same population exposed to apparently equivalent conditions on another occasion may behave differently, with both outcomes remaining equally valid manifestations of real-world behavior. This paper examines the consequences of this discussion for evaluating crowd and virtual human simulation. Drawing on research in behavioral simulation and philosophy of scientific modeling, we discuss truth, empirical agreement, validity, reliability, and usefulness. We argue that ``better'' should not be equated with proximity to a unique observed outcome. Instead, claims of improvement should be grounded in multiple complementary dimensions, including empirical fidelity, coherence, plausibility, behavioral diversity, generalization, robustness, explanatory validity, and application validity. 
\end{abstract}


\IEEEpeerreviewmaketitle

\section{Introduction}

A recurrent claim in computational research is that a new method ``improves the state of the art.'' In domains such as AI and computer vision, this claim can often be operationalized through a benchmark: predictions are compared with annotated reference data, and improvement is expressed through a reduction in error or an increase in a task-specific metric.

The same reasoning becomes problematic when the object being modeled is human behavior. Consider a pedestrian entering a public square. A real-world recording may show that the pedestrian followed trajectory $T_1$. Yet $T_1$ is not necessarily the only correct trajectory. A slightly different path, speed profile, interpersonal distance, or avoidance decision might have been equally plausible. 

This idea is central to crowd simulation and virtual human research. Existing work has long recognized difficulties in validating crowd models and comparing simulation algorithms~\cite{Jung2008}\cite{pelechano2008presence}\cite{wolinski2014calibration}. More generally, validation of human behavior representation is complicated by the nondeterministic nature of human behavior~\cite{goerger2005validation}. Work on virtual human animation similarly shows that realism evaluation remains an active research problem involving objective, subjective, and hybrid approaches~\cite{rekik2024survey}\cite{Knob2024}.

The problem also connects to a broader question in philosophy of science: what gives a computational model credibility when it cannot simply be evaluated by direct comparison with the world? Winsberg~\cite{winsberg2006reliability} argues that reliability in computer simulation depends not only on agreement with observations but also on the credentials of the theories, models, and techniques used to construct the simulation. Oreskes et al.~\cite{oreskes1994verification} question strong notions of verification and validation for numerical models of open natural systems, emphasizing nonuniqueness and arguing that agreement with observations can provide confirmation, but cannot establish the truth of a model. Philosophical work on models and idealization further challenges the assumption that scientific usefulness requires literal truth~\cite{cartwright1983laws}\cite{weisberg2013simulation}. 

We therefore formulate the main question one step earlier than conventional model validation:

\begin{quote}
\textbf{What does it mean for one behavioral simulation to be better than another?}
\end{quote}

Our central principle is:

\begin{center}
\emph{What does “better” mean when comparing behavioral simulations in the absence of a unique ground truth?}
\end{center}

Consequently: 

\begin{center}
\emph{Behavioral observation $\neq$ unique behavioral ground truth.}
\end{center}

This leads to a second principle that guides the paper:

\begin{quote}
A simulated behavioral outcome may be valid even if it has not been
directly observed, provided that it belongs to the space of plausible
behaviors under the modeled conditions.
\end{quote}

The challenge, however, is that this space of plausible behaviors is
not directly observable. Evaluation must therefore provide evidence
that a simulated outcome is consistent with this space rather than
simply measure its distance from a single observed realization.

The main contributions envisioned for this paper are:
\begin{itemize}
    \item an analysis of why conventional state-of-the-art comparison can be misleading for behavioral simulation;
    \item a conceptual clarification of the relationships among observed behavior, reference data, behavioral ground truth, validity, and coherence;
    \item a multidimensional framework for evaluating crowd and virtual human simulations;
\end{itemize}

\section{Existing Perspectives on Behavioral Validation}

The difficulty of validating human behavior models is not new. Goerger et al.\ \cite{goerger2005validation} discuss validation of human behavior representation in the presence of nondeterministic behavior and the role of expert judgment and face validation.

Within crowd simulation, Pelechano et al.\ \cite{pelechano2008presence} explored presence as a possible measure for validating virtual crowd behavior. Wolinski et al.\ \cite{wolinski2014calibration} approached the complementary problem of fair model comparison through optimization-based calibration against reference data. Cassol et al.~\cite{cassol2017} discuss validating simulation results in egress scenarios.

These applied concerns mirror the philosophical literature. Model credibility is not exhausted by output matching \cite{winsberg2006reliability}; confirmation of complex numerical models is necessarily limited \cite{oreskes1994verification}; idealization is an integral component of scientific modeling \cite{cartwright1983laws}; and the dimensions in which a model should resemble its target depend on modeling goals \cite{weisberg2013simulation}.

Together, these perspectives suggest that behavioral validity cannot generally be reduced to a single metric.

\section{Truth, Validity, and Reliability in Simulation}

Before asking whether a behavioral simulation is better than others, it is necessary to clarify what kind of epistemic claim is being made.

\subsection{Truth is not the same as usefulness. Not being true does not necessarily mean being useless.}

Scientific models are necessarily selective representations of their targets. Cartwright's~\cite{cartwright1983laws} analysis of scientific laws and idealized models challenges the idea that explanatory success depends on a literally true representation of every aspect of reality. For behavioral simulation, this is particularly relevant: a crowd model does not need to reproduce every cognitive, physiological, social, and physical process of a human being in order to be scientifically useful for a specified question.

The relevant question is therefore often not whether the model is ``true'' in an unrestricted sense, but whether its abstractions are appropriate for the phenomenon and purpose under investigation. This makes the question difficult to answer: how should I know that a specific model is appropriate for verifying a real event? 

\subsection{Validation is necessarily partial}

Oreskes et al.~\cite{oreskes1994verification} argue that numerical models of open natural systems cannot be conclusively verified or validated because access to the natural system is incomplete and model outputs can be nonunique. Agreement between observation and prediction can provide confirmation, but such confirmation remains partial.

Behavioral simulation presents an even more explicit form of nonuniqueness. The same scenario can legitimately lead to multiple human actions. Consequently, agreement with one observed realization can support a model but cannot by itself establish that alternative realizations are invalid.

\subsection{Reliability without unique truth}

Winsberg~\cite{winsberg2006reliability} asks how simulations acquire credibility when direct comparison with reality is unavailable or insufficient. His account emphasizes the epistemic history of modeling practices, including the theories, approximations, numerical techniques, and prior successes that support confidence in simulation results.

This consideration is useful for behavioral simulation:

\begin{equation}
\text{Reliability} \neq \text{exact reproduction of one observed outcome}.
\end{equation}

A model may be reliable for a stated scientific or operational purpose when generating outcomes that differ from a particular recorded behavior, since it is coherent and plausible.

\subsection{Similarity, idealization, and purpose}

Weisberg treats modeling as a target-directed activity and emphasizes that the relevant dimensions of similarity between a model and its target depend on scientists' goals \cite{weisberg2013simulation}. This suggests that behavioral evaluation should explicitly state which properties must be preserved and why.

Thus, rather than asking whether a simulation is globally ``realistic,'' an evaluation should ask whether it represents the behavioral features relevant to its intended scientific claim.

\section{From Prediction Error to Behavioral Validity}

\subsection{The conventional ground-truth paradigm}

For many prediction problems, evaluation $E$ can be represented as
\begin{equation}
    E = d(C_{real},C_{simulated}),
\end{equation}
where $C_{real}$ and $C_{simulated}$ are, respectively, the real reference target and the simulated one, and $d$ is an error or task-specific comparison metric. Under controlled conditions, a smaller $E$ provides evidence that one model predicts the reference target more accurately.

This paradigm is powerful because it makes comparison quantitative and reproducible. However, it implicitly assumes that the target represents the only acceptable result. For behavioral simulation, this formulation may be too restrictive. Indeed, $C_{real}$ is commonly not know and unique, i.e., there can be a set of valid $C_{real}$. From the simulation side, methods often include a random component to produce varied results and cover a range of possible outcomes~\cite{Musse2021}. Instead, the same simulation conditions may admit a set of plausible behaviors $B$.

Let $X$ denote the set of conditions under which behavior occurs,
including the relevant environmental, population, scenario, and initial
conditions. Under the same $X$, multiple behavioral outcomes may be
plausible. We denote this space as
\begin{equation}
    \mathcal{B}(X)
    = \{B : B \text{ is behaviorally plausible under } X\}.
\end{equation}

The objective is therefore not necessarily to reproduce one observed
behavior $B_{\mathrm{real}}$, but to generate a simulated behavior
$B_{\mathrm{simulated}}$ that is consistent with the space of plausible
behaviors under the same conditions:
\begin{equation}
    B_{\mathrm{simulated}} \sim p(B \mid X).
\end{equation}

Accordingly, evaluation cannot in general be reduced to
\begin{equation}
    E = d(B_{\mathrm{real}}, B_{\mathrm{simulated}}).
\end{equation}

Instead, a more appropriate abstraction is
\begin{equation}
    E = d(B_{\mathrm{simulated}}, \mathcal{B}(X)),
\end{equation}
where $d$ expresses how consistent the simulated behavior is with the
space of behaviorally plausible outcomes under conditions $X$.

Therefore, a trajectory, gaze pattern, emotional response, collision-avoidance maneuver, or group configuration observed in reality is a sample from this behavioral process. It may provide extremely valuable validation evidence without defining the only valid output.

\subsection{Why ``Closer to the Data'' Is Not Always ``Better''}

Crowd simulation research has proposed quantitative comparisons against reference trajectories and calibration procedures designed to make model comparisons fairer \cite{Jung2008}\cite{wolinski2014calibration}. Such approaches are essential and should remain part of behavioral evaluation. The issue is not whether real data should be used, but what can legitimately be concluded from proximity to those data.

Consider two models evaluated against a recorded pedestrian trajectory. Model $A$ reproduces that trajectory almost exactly. Model $B$ generates a distribution of different trajectories, including the recorded trajectory and several alternatives that are behaviorally plausible.

A pointwise trajectory metric may rank $A$ above $B$. However, $B$ may provide a better representation of the variability of human navigation. Conversely, diversity alone is insufficient: a model that produces many trajectories, including unrealistic ones, should not be rewarded merely for variability.

\section{Our proposal: A Multidimensional View of ``Better''}

We propose that claims of improvement in behavioral simulation should explicitly state the dimension or dimensions in which improvement occurs, and most importantly, that a unique answer is often not relevant. 

Based on the preceding discussion, we propose a multidimensional
framework for the evaluation of behavioral simulations. Rather than
treating model quality as a single property, we distinguish seven
complementary dimensions, summarized in Table~\ref{tab:dimensions}.
These dimensions are not intended as an exhaustive taxonomy, but as
an initial framework for reasoning about what it means for one
behavioral simulation to be better than another.

\begin{table}[t]
\centering
\caption{Initial dimensions for evaluating behavioral simulations.}
\label{tab:dimensions}
\begin{tabular}{p{0.19\linewidth}p{0.71\linewidth}}
\toprule
\textbf{Dimension} & \textbf{Evaluation question} \\
\cmidrule(lr){1-2}
Empirical fidelity &
Does the model reproduce behavioral phenomena supported by empirical observations? \\
\cmidrule(lr){1-2}
Plausibility &
Are generated behaviors credible, natural, and contextually appropriate? \\
\cmidrule(lr){1-2}
Behavioral diversity &
Does the model represent meaningful variability among individuals, repetitions, and possible outcomes? \\
\cmidrule(lr){1-2}
Generalization &
Does behavioral validity persist in scenarios, populations, densities, geometries, or conditions different from calibration conditions? \\
\cmidrule(lr){1-2}
Robustness &
Do the relevant conclusions persist under reasonable variations in parameters, initial conditions, assumptions, and representations? \\
\cmidrule(lr){1-2}
Application validity &
Is the model sufficiently reliable for the scientific, operational, or decision-making purpose for which it is intended? \\
\bottomrule
\end{tabular}
\end{table}

\textbf{Empirical fidelity.}
Empirical fidelity measures the extent to which simulated behaviors agree with
behavioral patterns observed in empirical data. Such agreement may concern
specific quantities, distributions, trends, or other observable properties. 

\textbf{Plausibility.}
Plausibility evaluates whether simulated behaviors are perceived as credible,
natural, and compatible with the context being modeled. A behavior may be
plausible even when it does not reproduce a particular observed realization. In particular, it can also include perceptual studies.

\textbf{Behavioral diversity.}
Behavioral diversity evaluates whether the simulation represents the
variability that naturally exists among individuals and across repeated
instances of similar situations. It therefore considers the range of plausible
behaviors rather than agreement with a single behavioral outcome. Specifically, in crowd simulation, we typically run several executions to measure results and variability.

\textbf{Generalization.}
Generalization evaluates whether the model maintains its behavioral validity
under conditions different from those used for calibration or training.
These conditions may include different populations, environments, densities,
or scenarios.

\textbf{Robustness.}
Robustness evaluates whether relevant simulation conclusions remain stable
under reasonable variations in parameters, initial conditions, assumptions,
or representations. It concerns the stability of conclusions rather than the
reproduction of identical simulation outcomes. In crowd simulation, it is desirable to test methods across varied scenarios and evaluate whether velocities, distances, and densities, for instance, are consistent with real-world observations.

\textbf{Application validity.}
Application validity evaluates whether the model provides sufficiently
reliable information for its intended scientific, operational, or
decision-making purpose. Consequently, the required level and type of validity
depend on how the simulation will be used. Here, explanations and discussions are relevant.

This motivates a compact reformulation:
\begin{equation}
\text{Better} \neq \text{closer to a unique truth}.
\end{equation}

Instead,
\begin{equation}
\text{Better} =
\substack{
\text{stronger evidence for specified dimensions} \\
\text{of validity and reliability}
}.
\end{equation}

\section{A Case-study of validation}
\label{sec:case-study}

Comparison with real-world observations is often treated as one of the
strongest forms of evidence in simulation evaluation. However, disagreement
between simulated and observed values does not necessarily imply that a model
is invalid or useless. This is particularly relevant in behavioral simulation,
where the conditions under which real-world data are collected may differ
from the conditions that the model is intended to represent.

An example can be found in our previous work on the evaluation of an egress
simulation model~\cite{Cassol2016}. In that study, CrowdSim~\cite{cassol2017crowdsim}~\footnote{A software used to simulate crowds} was used to
evaluate alternative evacuation plans for a real nightclub. Three evacuation
strategies were first simulated, and one of them was selected according to
criteria including evacuation time and crowd density. The selected plan was
then executed in a real evacuation exercise involving 240 participants,
allowing simulated and real-world observations to be compared under the same
evacuation plan.

The comparison revealed clear numerical differences. The simulated evacuation
was completed in 142 seconds, whereas the real exercise required 175 seconds.
The maximum density was also different: 5.4 persons/m$^2$ in the simulation
and 4.5 persons/m$^2$ in the real exercise. Similarly, the maximum density
occurred at 40 seconds in the simulation and at 50 seconds in the real
experiment. Thus, if model quality were assessed exclusively in terms of
numerical agreement with observations, these discrepancies could be
interpreted as evidence of model error.

However, other aspects of the results tell a different story. Most notably,
both the simulation and the real exercise identified exactly the same critical
location: the stairs on the second floor were the region of highest crowd
density. More importantly, the simulation had already identified this region
before the real exercise was conducted. The model was therefore informative
for the intended decision-making problem even though its numerical predictions
did not exactly reproduce the subsequently observed values.

This example also illustrates a more fundamental difficulty in treating
real-world observations as ground truth. The real-world experiment was an
evacuation drill, not an actual emergency. Participants knew that they were
taking part in an exercise and did not necessarily behave as they would under
real emergency conditions. In particular, participants tended to respect
interpersonal space, resulting in lower crowd densities than those produced
by the simulation~\cite{Cassol2016}, resulting in a higher time to evacuate. Consequently, although the
experiment provided real-world data, these observations cannot automatically
be regarded as ground truth for human behavior during an actual emergency.

The distinction is important. Real-world data constitute empirical evidence,
but empirical observations and ground truth are not necessarily equivalent.
A discrepancy may originate from limitations of the model, but it may also
reflect differences between the conditions represented by the simulation and
those under which observations were obtained. Therefore, numerical distance
from observed data cannot, by itself, determine whether a behavioral
simulation is successful.

More generally, this case illustrates that \emph{agreement}, \emph{validity},
and \emph{usefulness} should not be treated as interchangeable concepts. A
simulation may fail to reproduce exact observed quantities while still
capturing decision-relevant properties of the phenomenon, such as the location
of critical congestion, the emergence of potentially unsafe conditions, or
the relative performance of alternative strategies. Conversely, numerical
agreement on a particular output does not necessarily demonstrate that the
underlying behavioral mechanisms are adequately represented.

This leads to an important consequence for simulation comparison. Consider two
models evaluated against an observed evacuation time of 175 seconds. A first
model predicts 170 seconds but fails to identify the critical congestion
region, whereas a second predicts 142 seconds but correctly identifies where
congestion occurs and correctly ranks alternative evacuation strategies. It is
not meaningful to claim that the first model is unconditionally ``better''
merely because its evacuation time is closer to the observed value. Which
model is preferable depends on the purpose for which the simulation is being
used.

Thus, rather than asking only whether a simulation reproduces reality, its
evaluation should also ask \emph{which properties of reality need to be
reproduced, for what purpose, and with what consequences for the conclusions
drawn from the simulation}. In this sense, a model can be empirically
imperfect yet scientifically informative and practically useful. This example
supports the broader argument developed in this paper: being closer to
observed data is one possible dimension of model quality, but it is not a
universal definition of what it means for one behavioral simulation to be
better than another.

\subsection{Evaluation According to the Proposed Dimensions}

We now revisit this experiment using the dimensions proposed in
Table~\ref{tab:dimensions}. The purpose is not to retrospectively claim that
the original evaluation addressed all dimensions equally, but to illustrate
how the proposed framework can make explicit what evidence is available,
what claims it supports, and where the evaluation remains incomplete.

\textbf{Empirical fidelity.}
The simulation was directly compared with observations from a real evacuation
exercise involving 240 participants. Although the numerical results were not
identical, the simulation reproduced relevant empirical characteristics,
including the identification of the second-floor stairs as the location of
highest crowd density.

\textbf{Plausibility.}
The simulated evacuation produced behaviors compatible with an egress
scenario, but the experiment also revealed an important behavioral difference.
Participants in the real exercise tended to preserve interpersonal space,
whereas simulated agents reached higher densities. This difference illustrates
that plausibility must be interpreted relative to the behavioral conditions
being represented.

\textbf{Behavioral diversity.}
The original evaluation did not explicitly compare distributions of multiple
real and simulated executions. Consequently, the extent to which CrowdSim
reproduces the natural variability of evacuation behavior cannot be established
from this experiment alone.

\textbf{Generalization.}
The case study provides evidence for one real environment and one evacuation
exercise. It therefore does not, by itself, establish that the observed
agreement generalizes to different buildings, populations, crowd densities,
or emergency conditions.

\textbf{Robustness.}
Different evacuation strategies were simulated before the real exercise,
providing evidence that the model can be used to investigate alternative
configurations. However, a systematic robustness analysis under variations
of parameters, initial conditions, and behavioral assumptions was not the
objective of the original experiment.

\textbf{Application validity.}
The strongest evidence provided by this case concerns the intended application.
Before the real exercise, the simulation was used to compare three evacuation
strategies and identify potentially critical regions. The fact that the
second-floor stairs were subsequently observed as the region of highest
density provides evidence that the simulation was informative for evacuation
planning despite discrepancies in the exact numerical predictions.

The case study therefore does not lead to a binary conclusion that the
simulation is either valid or invalid. Instead, it produces a validity
profile: relatively strong evidence exists for empirical fidelity regarding
some relevant properties and for the intended application, whereas evidence
for behavioral diversity, generalization, and robustness is more limited.

This illustrates the central purpose of the proposed framework. Evaluation
should not collapse heterogeneous evidence into a single judgment of model
quality. Rather, it should make explicit which dimensions are supported by
the available evidence and which claims remain outside the demonstrated
validity boundary.

An important limitation of this retrospective analysis is that the evaluation framework was not available when the original experiment was
designed. Published results provide only a subset of the simulation and
experimental data that would be required to evaluate all dimensions in
Table~\ref{tab:dimensions}. Therefore, the absence of evidence for a
particular dimension should not be interpreted as evidence that the model
fails in that dimension.

This observation also highlights a practical role of the proposed framework.
Evaluation should not begin only after simulations have been executed.
Researchers should identify, during experimental design, which dimensions
of validity and reliability they intend to support and ensure that the
necessary simulation outputs, behavioral observations, repetitions, and
experimental conditions are recorded accordingly. In this sense, the
framework can serve not only as an evaluation protocol, but also as a guide
for simulation experiment design and data collection.

Consequently, instead of the generic statement
\begin{quote}
``Our method replicates a real-life scenario,''
\end{quote}
a more informative claim based on the evidence available in the
published study would be:
\begin{quote}
``Our method provides evidence of empirical fidelity for relevant
properties of the observed evacuation and of application validity for
evacuation planning. The reported results, however, do not provide
sufficient evidence to assess behavioral diversity, generalization,
or robustness.''
\end{quote}

\section{Discussion}

The absence of a unique behavioral ground truth should not be interpreted
as an argument against quantitative evaluation. On the contrary, it requires
evaluation to be more explicit about what is being measured, what evidence
supports a claim, and which aspects of model validity and reliability are
actually demonstrated.

Real-world observations remain essential sources of evidence. Trajectories,
motion-capture recordings, evacuation exercises, perceptual studies,
physiological measurements, and large-scale behavioral datasets can all
provide strong empirical support for a simulation model. The methodological
problem arises when a particular observation is implicitly elevated from
\emph{a realization} of human behavior to \emph{the behavior} that a
simulation should reproduce. For intrinsically variable phenomena, proximity
to one observation is evidence of empirical agreement, but it is not by
itself a complete measure of model quality.

The framework proposed in Table~\ref{tab:dimensions} addresses this problem
by replacing a single notion of ``better'' with a multidimensional evaluation.
A model may provide stronger evidence than another in empirical fidelity,
while another may better represent behavioral diversity, generalize to new
conditions, or provide more reliable information for a particular
application. Consequently, claims of improvement should identify the
dimensions in which improvement is supported rather than imply an
unqualified global superiority.

The case study illustrates this distinction. The CrowdSim experiment showed
numerical differences between simulated and observed evacuation time and
density, while correctly identifying the critical congestion region and
providing useful information for evacuation planning. Under a metric based
only on numerical proximity, part of this evidence could be overlooked.
Under the proposed framework, the different results contribute to different
dimensions of evaluation and therefore support different claims about the
model.

At the same time, the retrospective application of the framework exposes an
important methodological limitation. The original experiment was not designed
to collect evidence for all the dimensions proposed here. The published
results consequently allow some dimensions to be examined, while others
cannot be adequately assessed. Importantly, absence of reported evidence for
behavioral diversity, generalization, or robustness cannot be interpreted as
evidence that the model fails in these dimensions.

This observation suggests that the framework has a role that precedes model
evaluation. Researchers should decide, during experimental design, which
claims they intend to make and which dimensions of validity and reliability
are relevant to those claims. This decision can then determine which
simulation outputs must be recorded, how many repetitions are required,
which behavioral variables should be observed, which scenarios should be
tested, and what real-world or perceptual evidence should be collected.
Evaluation can therefore be considered part of simulation design rather than
only a final step performed after results have been produced.

The proposed dimensions should not be interpreted as an exhaustive or
universal taxonomy. Different behavioral simulation problems may require
different subsets of dimensions, metrics, and forms of evidence. Rather, the
framework provides a structure for making explicit what ``better'' means in
a particular study and for connecting that claim to the evidence required
to support it.

\section{Conclusion}

For many behavioral simulation problems, there is no single trajectory, motion, decision, or interaction that constitutes the uniquely correct output. Real-world observations remain essential, but they should often be understood as samples from a space of possible human behaviors rather than as deterministic targets.

We argue that the question ``Is the simulation close to ground truth?'' should therefore be complemented by a broader question:

\begin{quote}
\textbf{What evidence allows us to claim that this behavioral model is good or better than other?}
\end{quote}

Answering this question requires identifying the behavioral claim, purpose, type of evidence, dimension of improvement, admissible variability, and validity boundaries. Establishing such practices could make state-of-the-art comparisons in crowd and virtual human simulation more meaningful, transparent, and scientifically defensible.

\section*{Acknowledgment}
This study was partly financed by the Conselho Nacional de Desenvolvimento Científico e Tecnológico - Brazil (CNPq), by Conselho Nacional de Desenvolvimento Científico e Tecnológico - Brazil (INCT SiMAI, CNPq \#408330/2024-4), and by Kunumi Institute. 

\bibliographystyle{IEEEtran}
\bibliography{references}

\end{document}